\documentclass[]{jdsart}

\volume{0}
\issue{0}
\pubyear{2026}
\articletype{research-article}
\doi{0000}

\usepackage{amsfonts,amsmath,amssymb,amsthm}
\usepackage{lipsum}
\usepackage{float}
\usepackage{amsmath, amssymb, amsfonts}
\usepackage{bm}
\usepackage{graphicx}
\usepackage{booktabs}
\usepackage{algorithm}
\usepackage{float}
\usepackage{enumitem}
\usepackage{setspace}
\usepackage{hyperref}
\usepackage{tabularx}
\usepackage{array}
\usepackage{subcaption}
\usepackage{caption}
\usepackage{booktabs}
\usepackage{multirow}
\usepackage[table]{xcolor}
\usepackage{svg}

\begin{document}

\begin{frontmatter}

\title{Regularized Principal Component Analysis for Multivariate Two-way Hybrid Data}

\author[1]{\inits{M.}\fnms{Mobina} \snm{Pourmoshir}}
\author[1]{\inits{M.}\fnms{Mehdi} \snm{Maadooliat}\ead{mehdi.maadooliat@mu.edu}\thanksref{f1}}
\thankstext[type=corresp,id=f1]{Corresponding author.}
\address[1]{Department of Mathematical and Statistical Sciences, \institution{Marquette University}, \cny{USA}}

\runtitle{Regularized PCA for Multivariate Two-way Hybrid Data} 

\begin{abstract}
Modern scientific studies collect multiple types of measurements on a common set of subjects. Some variables are functional, observed as curves or images over an ordered domain such as time, space, or frequency. Others are non-functional, consisting of scalar or vector measurements. We refer to data sets that combine these measurement types as hybrid data. Such data arise in many areas, including neuroscience, environmental monitoring, and engineering. These different types of measurements are often analyzed separately, although important patterns may be shared across them. This paper proposes a unified approach for summarizing hybrid data using a small number of interpretable components. The method is designed for settings where the data may contain smooth patterns, inactive regions, or irrelevant variables. The framework allows different penalties to be assigned to different data blocks, so that regularization reflects the structure and scientific role of each measurement type. The method can also use structure in both directions of the data matrix, when rows and columns have meaningful ordering. We develop a practical estimation algorithm and data-driven rules for tuning parameters. Simulation studies and a real data application show that combining different penalties improves reconstruction accuracy and produces more stable components in two-way hybrid data.
\end{abstract}


\end{frontmatter}

\section{Introduction}
\label{sec:intro}

Modern scientific studies increasingly collect data with more than one type of structure.  In many applications, each observational unit is described not only by scalar or vector measurements, but also by functional objects such as curves, images, surfaces, or time-indexed trajectories. Examples include biomedical studies that combine clinical covariates with longitudinal measurements or imaging features, and environmental studies that record spatial fields together with station-level variables. We refer to such data as \emph{hybrid data}. In this paper, we consider data with two related forms of complexity. First, the data are hybrid in the columns: each subject may be observed through several functional variables, together with scalar or vector covariates, while no structure is assumed across rows, as in the case of independent observational units. Second, the data are \emph{two-way hybrid}: in addition to hybrid column structure, the rows of the data matrix may also have meaningful structure. For example, rows may be ordered by time, space, or another domain, while columns may contain multiple functional and non-functional data blocks. The goal is to develop a principal component analysis framework that respects these different sources of structure while remaining computationally simple and interpretable.

Functional principal component analysis (FPCA) is a standard tool for dimension reduction in functional data analysis \citep{ramsay2005functional}. It represents a sample of curves through a small number of dominant modes of variation. Each mode consists of two parts: a loading function, which describes the shape of the variation over the functional domain, and a set of scores, which measure how strongly each subject expresses that pattern. In applications, functional observations are typically recorded on a finite grid. After discretization, the data can be arranged as a matrix whose rows correspond to subjects and whose columns correspond to grid points. In this representation, the leading FPCA component is closely related to a rank-one matrix approximation: the left singular vector gives the subject scores, while the right singular vector gives the discretized loading function \citep{huang2008functional}. This connection provides a natural link between FPCA and singular value decomposition, and it motivates matrix-factorization approaches for functional data.

Although classical FPCA is effective for identifying dominant patterns of variation, the estimated loading functions can be unstable or overly rough when the curves are noisy or observed on a dense grid. Smooth FPCA methods address this issue by incorporating roughness penalties into the estimation process. For example, \citet{silverman1996smoothed} introduced a smoothed version of FPCA by modifying the inner product to penalize curvature. Later, \citet{huang2008functional} formulated smooth FPCA as a penalized rank-one approximation, in which the loading function is estimated subject to a roughness penalty, often based on a second-order derivative operator. In their formulation, a tuning parameter controls the strength of the penalty and, therefore, the degree of smoothness. This penalized rank-one approach is particularly useful because it retains the computational simplicity of SVD while producing loading functions that are smoother, more stable, and easier to interpret.

A second important direction is sparsity. In high-dimensional settings, principal component loadings may involve many small, noisy coefficients, making the components difficult to interpret. Sparse PCA addresses this problem by encouraging many loading
entries to be exactly zero. For multivariate vector data, \cite{huang2008sparse} formulated sparse PCA through regularized low-rank matrix approximation. In functional data analysis, sparsity is useful for identifying local regions of the domain that contribute most to the dominant variation; examples include locally sparse functional regression \citep{sparseRegression2017} and sparse FPCA methods \citep{SparsePCA2020}. In a rank-one PCA formulation, sparse estimation may be viewed schematically through a sparsity-inducing penalty on the loading vector. Smoothness and sparsity serve different purposes: smoothness suppresses high-frequency noise, whereas sparsity identifies the relevant regions or variables. For complex data, both features may be needed simultaneously.

Several extensions of FPCA have been proposed for multivariate functional data, where each subject is observed through multiple functions. In this setting, the observation for each subject belongs to a product Hilbert space. Multivariate FPCA methods use this product Hilbert-space structure to extract joint modes of variation across several functional variables. \cite{Happ_2018} introduced multivariate FPCA for data observed on different domains, while \cite{haghbin2023regMFPCA} extended this framework through regularization. A natural next step is therefore to develop a broader formulation that contains existing FPCA variants as special cases and extends beyond them to settings not covered by previous approaches, including the joint analysis of functional variables with non-functional scalar or vector features.

Hybrid PCA has been proposed to address this type of mixed structure. Early work by \cite{ramsay1997functional} considered principal component analysis for mixed data containing both vector-valued and functional observations, and \cite{jang2021principal} more recently developed a PCA framework for hybrid functional and vector data. This is a natural and important generalization because many modern datasets cannot be represented as purely functional or purely multivariate vector data. However, hybrid data introduce additional modeling questions that are not fully addressed by a single global form of regularization. Functional components should often be smoothed because they are indexed by continuous domains, whereas non-functional variables should be treated differently because they lack a natural ordering. Moreover, sparsity may be useful for both functional and non-functional variables, but the relevant sparsity structure may differ across functional blocks and vector blocks. A key contribution of our work is to treat this block-specific regularization as an integral part of hybrid PCA: different blocks may be assigned different penalties, such as smoothness, sparsity, group-lasso penalties, or combinations of these penalties, while still being linked through a common low-rank structure.

Another related line of work concerns two-way functional data. \cite{twoway_huang} developed two-way regularized SVD for functional data with structure in both directions. In two-way data, the rows and columns of the data matrix both carry meaningful ordering or grouping information. For example, rows may represent time points, spatial locations, or ordered subjects, while columns may represent functional measurements or features. In such settings, the rank-one approximation contains two interpretable singular directions: the left singular vector describes variation across the row domain, and the right singular vector describes variation across the column or feature domain. If both directions contain structure, then regularizing only the right singular vector may be insufficient. Our framework builds on this two-way perspective, but extends it beyond two-way functional data by allowing general penalties to be imposed on both singular directions and by accommodating hybrid column structure containing both functional and non-functional blocks. Thus, the proposed approach combines two forms of flexibility: block-specific penalties for heterogeneous features and two-way regularization for structured rows and columns.

\begin{figure}[!bth]
\centering
\includegraphics[width=0.93\textwidth]{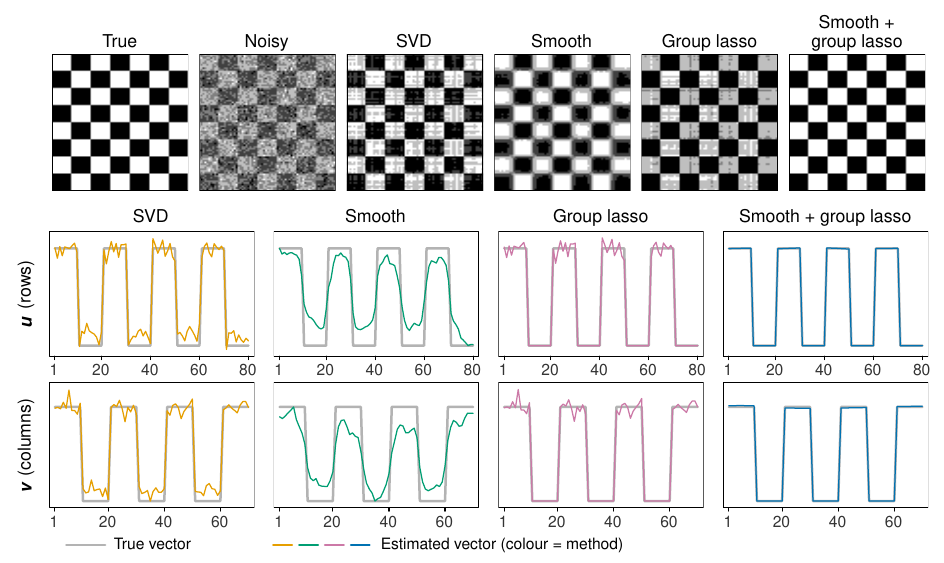}
\centering
\caption{Toy chessboard example illustrating regularized rank-one approximation. The first column shows the true chessboard and its noisy version. The second and third columns compare reconstructions obtained from unpenalized SVD and PCA with different regularization penalties, while the last column compares the estimated and true (gray) left and right component vectors.}
    \label{fig:chess}
\end{figure}

The need for two-way regularization is illustrated by the simple chessboard example in Figure~\ref{fig:chess}. This example is not intended to represent a full hybrid-data simulation. Instead, it isolates the effect of imposing different penalties in both singular directions. The example uses a block-structured chessboard signal with independent noise added, and the goal is to recover the original signal using a rank-one approximation under different choices of regularization for the two singular vectors. Because the true row and column patterns are piecewise constant, this setting is well-suited for comparing unpenalized SVD, smoothness penalties, group-lasso penalties, and their combination.

Figure~\ref{fig:chess} shows that the unpenalized SVD reconstruction retains substantial noise and produces jagged singular-vector estimates. A smoothness penalty removes part of the noise, but the estimated block boundaries remain blurred. A group-lasso penalty \citep{yuan2006model} encourages blockwise sparsity and reduces variation within selected groups, but it does not fully stabilize the reconstruction. In contrast, the combined smoothness and group-lasso penalties recover nearly piecewise-constant singular vectors and produce a reconstruction closest to the true chessboard. This example illustrates one of the central ideas of this paper: when structure is present in both singular directions, joint regularization of the left and right singular vectors can recover the underlying low-rank pattern more effectively than regularizing only one direction. Motivated by this idea, we develop a unified regularized PCA framework for multivariate \textit{two-way hybrid data}, where multiple functional and non-functional blocks are observed on a shared set of rows, and the row direction may also have functional or non-functional structure.

The proposed framework fills several gaps in the existing literature by providing a unified regularized approach for hybrid data containing both functional and non-functional variables. The framework separates the roles of smoothness and sparsity, allowing functional components to be smoothed while enabling variable selection for both functional features and non-functional features through appropriate sparsity penalties. In addition, the proposed methodology extends hybrid PCA to the two-way setting by permitting regularization in both singular directions, which is particularly relevant when the row dimension represents structured domains such as time or space. We further develop practical cross-validation procedures for selecting tuning parameters. These procedures are implemented as part of the \texttt{ReMPCA} package available through GitHub under repository \href{https://github.com/mobinapourmoshir/ReMPCA}{https://github.com/mobinapourmoshir/ReMPCA}, providing a practical route for applying the proposed methods across univariate, multivariate, two-way, and hybrid data settings.

The remainder of the paper is organized as follows. Section~\ref{sec:methodology} presents the proposed regularized two-way hybrid PCA framework. Section~\ref{sec:simulation} evaluates its performance through simulation studies. Section~\ref{sec:Application} illustrates the method using a real hybrid dataset. Section~\ref{sec:discussion} concludes with a discussion of extensions and future work.

\section{Methodology}
\label{sec:methodology}

We propose a regularized principal component framework for two-way hybrid data. The method is based on a rank-one matrix approximation, but the loading vector is partitioned according to the structure of the data. Functional blocks are allowed to be smooth, both functional and non-functional blocks may be sparse, and in the two-way setting the row direction may also be regularized. This gives a single formulation that includes ordinary PCA, smooth FPCA, sparse PCA, multivariate functional PCA, hybrid PCA, and two-way regularized PCA as special cases. Throughout this section, the data matrix is assumed to be centered. When variables are measured on different scales, blockwise standardization or pre-specified weights may be applied before estimation. For reference, Table~\ref{tab:notation} summarizes the main notation used throughout the methodology.

\begin{table}[!htbp]
\centering
\small
\caption{Summary of the main notation used in the proposed framework.}
\label{tab:notation}
\begin{tabular}{ll}
\toprule
Symbol & Meaning \\
\midrule
$n$ & Number of rows or observational units \\
$p$ & Number of functional variable blocks \\
$k$ & Number of non-functional variable blocks \\
$m_j$ & Number of grid points in functional block $j$ \\
$q_\ell$ & Number of variables in non-functional block $\ell$ \\
$d$ & Total number of columns in the hybrid data matrix \\
$\bm{X}_j$ & $j$th functional data block \\
$\bm{Y}_\ell$ & $\ell$th non-functional data block \\
$\bm{X}$ & Combined hybrid data matrix \\
$\bm{u}$ & Row-direction component or score vector \\
$\bm{v}$ & Feature-direction loading vector \\
$\bm{v}_{F,j}$ & Loading vector for functional block $j$ \\
$\bm{v}_{N,\ell}$ & Loading vector for non-functional block $\ell$ \\
$\sigma$ & Component weight \\
$\bm{\Omega}_{\bm u},\bm{\Omega}_j$ & Row and functional-block roughness matrices \\
$\alpha_{\bm u},\alpha_j$ & Row and functional-block smoothing parameters \\
$\gamma_{\bm u},\bm{\gamma}_{\bm v}$ & Row and feature sparsity parameters \\
$\bm{S}_{\bm u},\bm{S}_{\bm v}$ & Smoothing operators \\
$\bm{h}_{\bm u},\bm{h}_{\bm v}$ & Sparsity/thresholding operators \\
\bottomrule
\end{tabular}
\end{table}
\subsection{Hybrid Data Representation}
\label{subsec:hybrid_representation}

Suppose that $n$ subjects are observed on $p$ functional variables and $k$ non-functional variable blocks. The $j$th functional variable is represented by $\bm{X}_j \in \mathbb{R}^{n \times m_j}$, with $m_j$ denoting the number of regular grid points on its domain, for $j=1,\ldots,p$. Thus
\[
\bm{X}_j =
\begin{bmatrix}
x_{1j}(t_{j,1}) & \cdots & x_{1j}(t_{j,m_j})\\
\vdots          & \ddots & \vdots\\
x_{nj}(t_{j,1}) & \cdots & x_{nj}(t_{j,m_j})
\end{bmatrix}.
\]

The non-functional blocks are denoted by $\bm{Y}_\ell \in \mathbb{R}^{n\times q_\ell}$, where $q_\ell$ is the number of scalar or vector features in the $\ell$th block, for $\ell=1,\ldots,k$. The use of $k$ blocks provides a general representation in which different groups of non-functional features may be assigned different penalties, left unpenalized, or tuned separately according to the application. The hybrid data matrix is obtained by concatenating all blocks:
\[
    \bm{X}
    =
    [\,\bm{X}_1 \ \cdots \ \bm{X}_p \ \bm{Y}_1 \ \cdots \ \bm{Y}_k\,]
    \in \mathbb{R}^{n\times d},
    \qquad
    d=\sum_{j=1}^{p}m_j+\sum_{\ell=1}^{k}q_\ell .
\]
Each row corresponds to one subject, and each column corresponds either to a discretized functional measurement or to a non-functional feature. A rank-one hybrid component is written as $\bm{X} \approx \sigma \bm{u}\bm{v}^\top$, where $\sigma\geq 0$ is the component weight. The vector $\bm{u}\in\mathbb{R}^{n}$ describes the contribution of each subject to the component, while $\bm{v}\in\mathbb{R}^{d}$ describes the contribution of each variable or feature. Thus, $\bm{u}$ captures the subject direction and $\bm{v}$ captures the feature-loading direction of the rank-one approximation. The loading vector is partitioned according to the hybrid structure:
\[
    \bm{v} =
    \bigl(
    \bm{v}_{F,1}^\top,\ldots,\bm{v}_{F,p}^\top,
    \bm{v}_{N,1}^\top,\ldots,\bm{v}_{N,k}^\top
    \bigr)^\top,
\]
where $\bm{v}_{F,j}\in\mathbb{R}^{m_j}$ is the loading for the $j$th functional variable and $\bm{v}_{N,\ell}\in\mathbb{R}^{q_\ell}$ is the loading for the $\ell$th non-functional block. For notational convenience, the variables are ordered with the functional blocks first and the non-functional blocks second, although the ordering is arbitrary; the partition of $\bm{v}$ follows the same ordering as the columns of $\bm{X}$. The proposed method applies smoothness penalties to the functional loading blocks $\bm{v}_{F,1},\ldots,\bm{v}_{F,p}$, leaves the non-functional blocks unsmoothed, and applies sparsity penalties blockwise to encourage interpretable selection. In the two-way setting, the method also allows smoothness and sparsity penalties on the left singular vector $\bm{u}$ when the row direction is ordered or otherwise structured.

An additional consideration in hybrid data is that functional and non-functional blocks may differ substantially in both scale and representation dimension. For example, a functional variable may be observed on many grid points, whereas a non-functional block may contain only a small number of scalar or vector features. Without adjustment, such differences may cause some blocks to have a disproportionately large influence on the joint decomposition. Motivated by the weighting strategy used in multivariate functional PCA \citep{Happ_2018}, we therefore allow block-specific scaling weights to balance the contributions of the different data components. In the \texttt{ReMPCA} package, these weights are computed automatically by default using the inverse square root of the average variance of each block, although user-specified weights may also be supplied or the weighting may be disabled when the blocks are already comparable.

\subsection{Regularized Rank-One Approximation}
\label{subsec:regularized_rank_one}

The standard rank-one approximation represents the centered data matrix $\bm{X}$ by $\bm{u}\bm{v}^{\top}$, where $\bm{u}$ describes the row direction and $\bm{v}$ describes the feature-loading direction. However, this approximation does not use the structure of the data blocks and may be unstable or difficult to interpret when the data are noisy, high-dimensional, or composed of different types of variables. We therefore consider the more general regularized rank-one approximation
\begin{equation}
\label{eq:regularized_hybrid_objective}
    \min_{\bm{u},\bm{v}}
    \left\|\bm{X}-\bm{u}\bm{v}^{\top}\right\|_F^2
    +
    \sum_{r=1}^{J}\mathcal P_r^{(\bm{\theta})}(\bm{u},\bm{v}),
\end{equation}
where each $\mathcal P_r^{(\bm{\theta})}$ represents a structural penalty and $\bm{\theta}$ collects the corresponding tuning parameters. This formulation is intended to be modular: different penalties can be assigned to different parts of the data according to the scientific goal and the structure of the application. For example, smoothness penalties may be used for functional loadings \citep{silverman1996smoothed,huang2008functional}, sparsity penalties may be used to select important variables or active functional regions \citep{huang2008sparse,LassoTibshirani,fan2001}, and group penalties may be used when variables or grid points are naturally organized into blocks \citep{grouplassoYuan}. The same formulation also allows two-way penalties when both singular directions contain meaningful structure \citep{twoway_huang, allen2014generalized}. Thus, the proposed approach provides a comprehensive framework for two-way hybrid data rather than a method tied to one specific choice of penalty. The unpenalized components are obtained by setting the respective penalties to zero. In this paper, we focus on smoothness and sparsity, while keeping the framework open to other application-specific penalties.

For each functional loading $\bm{v}_{F,j}$, let $\bm{\Omega}_j\in\mathbb{R}^{m_j\times m_j}$ be a symmetric non-negative definite roughness matrix, for $j=1,\ldots,p$. The choice of $\bm{\Omega}_j$ determines the type of roughness that is penalized, whereas $\alpha_j$ controls the strength of that penalty. Following \citet{huang2008functional}, for equally spaced grid points we construct $\bm{\Omega}_j$ using second differences, so that larger values of the corresponding quadratic form are associated with greater second-order variation across adjacent grid points. Specifically, the penalty is based on terms of the form $v_{r+1}-2v_r+v_{r-1}$, which provide a discrete approximation to the second derivative. Thus, penalizing $\bm{v}^{\top}\bm{\Omega}_j\bm{v}$ discourages rapid changes in curvature and favors smoothly varying functional loadings. Other roughness matrices may be used when a different notion of smoothness is more appropriate for the application. Because $\bm{\Omega}_j$ defines the specific form of roughness being penalized, different scientifically reasonable choices may lead to different estimated loading shapes. When this choice is uncertain, we recommend comparing plausible roughness specifications and assessing whether the main estimated patterns remain stable across them.

Define the smoothing parameter vector $\bm{\alpha}_{\bm{v}} = (\alpha_1,\ldots,\alpha_p)^\top$, where $\alpha_j\geq 0$ controls the smoothness of the $j$th functional loading. Allowing a separate smoothing parameter for each functional block is important since different functional variables may have different noise levels, sampling resolutions, or degrees of smoothness. The corresponding block roughness matrix is
\[
    \bm{\Omega}_{\bm{\alpha}_{\bm v}}
    =
    \operatorname{diag}
    \left(
    \alpha_1\bm{\Omega}_1,\ldots,\alpha_p\bm{\Omega}_p,
    \bm{0}_{q_1\times q_1},\ldots,\bm{0}_{q_k\times q_k}
    \right).
\]
Thus, smoothness is imposed only on the functional loading blocks $\bm{v}_{F,1},\ldots,\bm{v}_{F,p}$. The non-functional blocks receive zero roughness penalties since they do not have an intrinsic functional ordering.

For two-way hybrid data, the row direction may also have meaningful structure, such as time or space. Let $\bm{\Omega}_{\bm{u}}\in\mathbb{R}^{n\times n}$ be a row-direction roughness matrix and let $\alpha_{\bm u}\geq 0$ control the amount of row smoothing. Define $\bm{\Omega}_{\alpha_{\bm u}}=\alpha_{\bm u}\bm{\Omega}_{\bm u}$. If the rows are unordered, we set $\alpha_{\bm u}=0$ and $\bm{\Omega}_{\alpha_{\bm u}}=0$, so that the penalty term reduces to the usual one-way hybrid smoothing penalty on the loading vector. The two-way smoothness penalty is
\begin{align}
\mathcal{P}_{\rm smooth}(\bm{u},\bm{v};\alpha_{\bm u},\bm{\alpha}_{\bm v})
&=
\bm{u}^\top(\bm{\Omega}_{\alpha_{\bm u}})\bm{u}\cdot \Vert \bm{v}\Vert^2
+
\Vert \bm{u}\Vert^2\cdot \bm{v}^\top(\bm{\Omega}_{\bm{\alpha}_{\bm v}})\bm{v} \nonumber+
\bm{u}^\top(\bm{\Omega}_{\alpha_{\bm u}})\bm{u}\cdot \bm{v}^\top(\bm{\Omega}_{\bm{\alpha}_{\bm v}})\bm{v}.
\label{eq:twoway_smooth_penalty}
\end{align}

Furthermore, sparsity is introduced through thresholding operators. Let $\bm h_{\bm u}^{[\gamma_{\bm u}]}(\cdot)$ denote a sparsity operator for the row direction, and let $\bm h_{\bm v}^{[\bm{\gamma}_{\bm v}]}(\cdot)$ denote a blockwise sparsity operator for the loading vector. Here
\[
    \bm{\gamma}_{\bm v}
    =
    (\gamma_1,\ldots,\gamma_p,\gamma_{p+1},\ldots,\gamma_{p+k})^\top
\]
controls sparsity separately for the functional and non-functional blocks of $\bm{v}$. For the $j$th functional block, $\gamma_j$ ranges from $0$, corresponding to no sparsity, to $m_j$, the number of grid points in that block. For the $\ell$th non-functional block, $\gamma_{p+\ell}$ ranges from $0$ to $q_\ell$, the number of variables in that block. Similarly, the row sparsity parameter $\gamma_{\bm u}$ ranges from $0$, corresponding to no sparsity in the row direction, to $n$, the total number of rows. The thresholding operator may be chosen as soft, hard, SCAD \citep{SparsePCA2020}, group-lasso thresholding, or any other sparsity rule.  In the implementation developed in this paper, the general objective in \eqref{eq:regularized_hybrid_objective} is specialized to the case of smoothness and sparsity penalties. Specifically, we take
\[
    \sum_{r=1}^{J}\mathcal P_r^{(\bm{\theta})}(\bm{u},\bm{v})
    =
    \mathcal P_{\mathrm{smooth}}(\bm{u},\bm{v})
    +
    \mathcal P_{\mathrm{sparse}}(\bm{u},\bm{v}).
\]
The smoothness penalty is used to stabilize functional components and, when appropriate, structured row directions. Here, $\mathcal P_{\mathrm{sparse}}(\bm{u},\bm{v})$ is implemented through the thresholding operators \citep{huang2008sparse} and is used to select important variables or active functional regions. Thus, the method studied here is a smooth-sparse special case of the broader regularized framework in \eqref{eq:regularized_hybrid_objective}.

The one-way case is obtained by setting $\alpha_{\bm u}=0$ and $\gamma_{\bm u}=0$, so that no row-direction regularization is applied. The smooth-only and sparse-only cases are obtained by setting the corresponding sparsity or smoothing parameters to zero. Define the smoothing operators
\[
    \bm{S}_{\bm u}^{[\alpha_{\bm u}]}
    =
    (\bm{I}_n+\alpha_{\bm u}\bm{\Omega}_{\bm u})^{-1},
    \qquad
    \bm{S}_{\bm v}^{[\bm{\alpha}_{\bm v}]}
    =
    (\bm{I}_d+\bm{\Omega}_{\bm{\alpha}_{\bm v}})^{-1}.
\]
The model is fitted by the following unified regularized power algorithm.

\begin{algorithm}[!htbp]
\caption{Unified Regularized Power Algorithm for Hybrid PCA}
\label{alg:unified_power}
\begin{enumerate}
    \item Initialize $\bm{u}$ and $\bm{v}$ from the leading rank-one SVD approximation of
    the data matrix $\bm{X}$.
    \item Repeat until convergence:
    \begin{enumerate}
        \item Update the row direction:
        \[
            \bm{u}
            =
            \bm{S}_{\bm u}^{[\alpha_{\bm u}]} \bm{h}_{\bm u}^{[\gamma_{\bm u}]}(\bm{X}\bm{v}),
        \]
        \item Update the feature direction:
        \[
            \bm{v}
            =
            \bm{S}_{\bm v}^{[\bm{\alpha}_{\bm v}]}\bm{h}_{\bm v}^{[\bm{\gamma}_{\bm v}]}(\bm{X}^\top \bm{u}).
        \]
        \item Normalize $\bm{v}$:
        \[
        \bm{v}= \bm{v}/\|\bm{v}\|
        \]
    \end{enumerate}

    \item Update $\bm{X} \leftarrow \bm{X}-\sigma \bm{u}\bm{v}^\top,$ where $\sigma=\bm{u}^\top \bm{X}\bm{v}$ and proceed to find the next principal component.
\end{enumerate}
\end{algorithm}

Different special cases are obtained by choosing the smoothing operators $\bm{S}_{\bm u}$ and $\bm{S}_{\bm v}$, and the thresholding operators $\bm{h}_{\bm u}$ and $\bm{h}_{\bm v}$, appropriately in Algorithm~\ref{alg:unified_power}. When a particular type of regularization is not used, the corresponding operator is set to the identity. Thus, the same algorithm covers unregularized PCA, smooth hybrid PCA, sparse hybrid PCA, smooth-sparse hybrid PCA, and two-way hybrid PCA.

For fixed $\mathbf{v}$, the objective in~\eqref{eq:regularized_hybrid_objective} is strictly convex in $\mathbf{u}$ when the smoothing penalty is active (i.e., $\alpha_u > 0$), and the update in step~2(a) is its unique minimizer. The same holds for the $\mathbf{v}$ update with fixed $\mathbf{u}$. Therefore, Algorithm~\ref{alg:unified_power} performs block coordinate descent~(BCD) with exact block minimization at each step. A standard result for BCD \citep{Tseng2001} guarantees that every limit point of the iterate sequence $\{(\mathbf{u}^{(t)}, \mathbf{v}^{(t)})\}$ is a stationary point of the regularized objective. Because the unpenalized objective is bounded below by zero and each iteration does not increase the objective value, the sequence of objective values converges monotonically. In practice, convergence is usually achieved in a small number of iterations.

The rank-one solution $(\hat{\bm{u}}, \hat{\bm{v}})$ is identifiable up to a joint sign flip: replacing $(\hat{\bm{u}}, \hat{\bm{v}})$ with $(-\hat{\bm{u}}, -\hat{\bm{v}})$ leaves the reconstruction $\hat{\sigma}\hat{\bm{u}}\hat{\bm{v}}^{\top}$ unchanged. For multiple components extracted by deflation, the components are jointly identifiable when the population rank-one approximation has a unique leading pair, which is guaranteed when the leading singular value of the regularized objective is strictly larger than the second. This is the standard condition for PCA identifiability and is assumed to hold throughout. We note that with sparse penalties the solution is not necessarily unique when multiple variable subsets give the same minimum objective value; in such settings, the tuning procedures in Section~\ref{subsec:tuning_component_extraction} can be used to guide toward more parsimonious solutions.

For fixed tuning parameters, the main computations in each iteration of Algorithm~\ref{alg:unified_power} are the matrix--vector products $\bm{X}\bm{v}$ and $\bm{X}^{\top}\bm{u}$, each requiring $O(nd)$ operations. Thresholding requires $O(n+d)$ operations. Although the smoothing operators $\bm{S}_{\bm u}$ and $\bm{S}_{\bm v}$ are represented as matrix inverses, they need not be formed explicitly. Instead, smoothing is performed by solving linear systems based on $\bm{I}_n+\alpha_{\bm u}\bm{\Omega}_{\bm u}$ and the block-specific functional roughness matrices. For the second-order roughness matrices used here, these systems are banded. Their factorizations can be computed once for fixed tuning parameters and reused across iterations, after which the smoothing updates require approximately $O(n+d)$ operations. Thus, the repeated products $\bm{X}\bm{v}$ and $\bm{X}^{\top}\bm{u}$ remain the dominant cost, giving approximately $O(nd)$ computation per power iteration and $O(nd)$ memory for the data matrix. For multiple components, the cost increases approximately linearly with the number of extracted components.

\subsection{Tuning and Component Extraction}
\label{subsec:tuning_component_extraction}

Similar to the tuning strategy used in \citet{huang2008functional}, we select the regularization parameters conditionally rather than through a full joint grid search. This keeps the computation manageable and separates the roles of smoothness and sparsity. For the feature-direction smoothing parameters, only functional blocks are included. For the $j$th functional loading, define $\bm{S}_{\bm v,j}^{[\alpha_{\bm v,j}]}=(\bm{I}_{m_j}+\alpha_{\bm v,j}\bm{\Omega}_j)^{-1}$. The smoothing parameter $\alpha_{\bm v,j}$ is selected by minimizing
\begin{equation}
\label{eq:gcv_feature}
    \mathrm{GCV}_{\bm v,j}(\alpha_{\bm v,j})
    =
    \frac{
    m_j^{-1}
    \left\|
    \{\bm{I}_{m_j}-\bm{S}_{\bm v,j}^{[\alpha_{\bm v,j}]}\}
    (\bm{X}^\top \bm{u})_j
    \right\|^2
    }
    {
    \left[
    1-m_j^{-1}\operatorname{tr}\{\bm{S}_{\bm v,j}^{[\alpha_{\bm v,j}]}\}
    \right]^2
    },
\end{equation}
where $(\bm{X}^\top \bm{u})_j$ denotes the subvector corresponding to the $j$th functional block. Non-functional blocks are excluded from this step because they do not impose smoothness penalties. When the row direction is ordered, the row smoothing parameter $\alpha_{\bm u}$ is selected by
\begin{equation}
\label{eq:gcv_row}
    \mathrm{GCV}_{\bm u}(\alpha_{\bm u})
    =
    \frac{
    n^{-1}
    \left\|
    \{\bm{I}_n-\bm{S}_{\bm u}^{[\alpha_{\bm u}]}\}\bm{X}\bm{v}
    \right\|^2
    }
    {
    \left[
    1-n^{-1}\operatorname{tr}\{\bm{S}_{\bm u}^{[\alpha_{\bm u}]}\}
    \right]^2
    } .
\end{equation}

Sparsity parameters are selected by $K$-fold cross-validation. Row sparsity $\gamma_{\bm u}$ is tuned by holding out columns of $\bm{X}$, while feature sparsity $\bm{\gamma}_{\bm v}$ is tuned by holding out rows of $\bm{X}$.

\begin{algorithm}[!t]
\caption{$K$-Fold CV for Sparsity Selection}
\label{alg_CvSparseAll}
\begin{enumerate}[leftmargin=*, itemsep=2pt, topsep=2pt]

\item \textbf{Feature sparsity:} Let $\Gamma_{\bm v}=\{\bm{\gamma}_{\bm v}^{(1)},\ldots,\bm{\gamma}_{\bm v}^{(R)}\}$ be the candidate set, ordered from least sparse to most sparse. Split the rows of $\bm{X}$ into $K$ folds. For $\bm{\gamma}_{\bm v}^{(r)}$ and fold $k$, fit Algorithm~\ref{alg:unified_power} to the training matrix $\bm{X}^{(-k)}$ and obtain $\widehat{\bm{v}}_{r}^{(-k)}$. For the held-out matrix $\bm{X}^{(k)}$ with $n_k$ rows, compute
\[
    \widehat{\bm{u}}_{r}^{(k)}
    =
    \frac{\bm{X}^{(k)}\widehat{\bm{v}}_{r}^{(-k)}}
    {\|\widehat{\bm{v}}_{r}^{(-k)}\|^2},
    \qquad
    \mathrm{Err}_{rk}^{({\bm v})}
    =
    \frac{
    \left\|
    \bm{X}^{(k)}
    -
    \widehat{\bm{u}}_{r}^{(k)}
    \left(\widehat{\bm{v}}_{r}^{(-k)}\right)^\top
    \right\|_F^2
    }
    {n_k d}.
\]

\item Obtain
\[
    \widehat{CV}_{r}^{({\bm v})}
    =
    \frac{1}{K}\sum_{k=1}^{K}\mathrm{Err}_{rk}^{({\bm v})},
    \qquad
    \hat{r}
    =
    \operatorname*{arg\,min}_{1\le r\le R}\widehat{CV}_{r}^{({\bm v})} .
\]

\item If the one-standard-error rule is used, compute
\[
    \widehat{SE}_{r}^{({\bm v})}
    =
    \left[
    \frac{1}{K(K-1)}
    \sum_{k=1}^{K}
    \left\{
    \mathrm{Err}_{rk}^{({\bm v})}-\widehat{CV}_{r}^{({\bm v})}
    \right\}^{2}
    \right]^{1/2},
\]
and choose
\[
    \tilde{r}
    =
    \max
    \left\{
    r:
    \widehat{CV}_{r}^{({\bm v})}
    \le
    \widehat{CV}_{\hat{r}}^{({\bm v})}
    +
    \widehat{SE}_{\hat{r}}^{({\bm v})}
    \right\}.
\]
Thus, ordinary CV selects $\bm{\gamma}_{\bm v}^{(\hat{r})}$, while the 1-SE rule selects $\bm{\gamma}_{\bm v}^{(\tilde{r})}$.

\item \textbf{Row sparsity:} To select $\gamma_{\bm u}$, repeat the same procedure after interchanging rows and columns. Specifically, split the columns of $\bm{X}$ into $K$ folds. For a candidate $\gamma_{\bm u}^{(r)}$, estimate $\widehat{\bm{u}}_{r}^{(-k)}$ from the training columns and reconstruct the held-out columns using
\[
    \widehat{\bm{v}}_{r}^{(k)}
    =
    \frac{
    \left(\bm{X}^{(k)}\right)^\top
    \widehat{\bm{u}}_{r}^{(-k)}
    }
    {\|\widehat{\bm{u}}_{r}^{(-k)}\|^2}.
\]
The held-out error, CV score, and optional 1-SE rule are computed in the same
way as above.

\end{enumerate}
\end{algorithm}

In applications, the tuning steps are carried out conditionally. We first select the feature-direction smoothness parameters $\alpha_{\bm v,1},\ldots,\alpha_{\bm v,p}$ using \eqref{eq:gcv_feature}. If the row direction is ordered, the row smoothing parameter $\alpha_{\bm u}$ is selected using \eqref{eq:gcv_row}. The sparsity parameters $\gamma_{\bm u}$ and $\bm{\gamma}_{\bm v}$ are then selected using Algorithm~\ref{alg_CvSparseAll}. In this algorithm, $\hat r$ denotes the candidate index selected by ordinary cross-validation, that is, the candidate with the smallest estimated CV error. Following the commonly used one-standard-error rule \citep{hastie2009elements}, we also consider a more parsimonious choice, denoted by $\tilde{r}$, which is the sparsest candidate whose CV error is within one standard error of the minimum. Thus, ordinary CV selects $\bm{\gamma}_{\bm v}^{(\hat r)}$, while the 1-SE rule selects $\bm{\gamma}_{\bm v}^{(\tilde{r})}$ when a more conservative sparse model is desired. The same convention is used for row sparsity.

This ordering of tuning steps is not mandatory; depending on the application, one may tune sparsity before smoothness or alternate between the two until the selected parameters stabilize. From a computational perspective, the main additional burden arises from tuning, since cross-validation requires repeated model fits over candidate sparsity parameters and folds. Because these fits are independent, they can be parallelized when $n$, $d$, or the tuning grid is large.

In practice, the regularization structure should be guided by both the scientific context and the observed structure of the data. Smoothness is appropriate for ordered directions such as time, age, or space, whereas sparsity is useful when inactive regions or irrelevant variables are plausible; when both features are expected, the two penalties may be combined. When the appropriate structure is uncertain, we recommend comparing a small number of scientifically reasonable penalty specifications and tuning ranges. Different choices of penalty type, tuning range, and the ordering of tuning or regularization steps may lead to different fitted components, so their stability and interpretation should be examined across plausible alternatives. The \texttt{ReMPCA} package facilitates this assessment by allowing alternative regularization and tuning specifications and by providing CV and GCV plots that show the behavior of the tuning criteria over the candidate parameter ranges. These diagnostic plots can be used to assess the sensitivity of the selected parameters and resulting components to different regularization choices, including the type and order of regularization and the associated tuning parameters.

More broadly, the \texttt{ReMPCA} package accommodates structured and hybrid data with meaningful row and column structure, including combinations of functional variables, scalar or vector covariates, images, surfaces, and other gridded objects. Standard PCA, sparse PCA, smooth FPCA, multivariate FPCA, hybrid PCA, and two-way regularized PCA arise as special cases within the same implementation. Users may assign block-specific penalties, applying smoothness to ordered functional or spatial components, leaving unordered covariates unsmoothed, and using sparsity to identify relevant variables, regions, or features. The package also provides visualization tools for fitted scores, loadings, and reconstructions, supporting practical implementation and interpretation of the resulting components.

\section{Simulation Study}
\label{sec:simulation}

We consider a rank-one multiblock simulation design to evaluate the effect of regularization in both singular directions. The simulation represents a two-way hybrid setting, where the row direction is governed by a functional pattern defined on a common row domain. The first and third blocks are functional variables, while the second block is a non-functional vector block. The true signal is generated as
\[
    \bm{X}=[\,\bm{X}_{1}\;\bm{X}_{2}\;\bm{X}_{3}\,],
    \qquad
    \bm{X}_{j}=\bm{u}\bm{v}_{j}^{\top},\quad j=1,2,3 .
\]
The row pattern is defined on the normalized row domain $s\in[0,1]$ by
\[
\bm{u}(s)
=
\begin{cases}
0, & 0\le s\le 1/2,\\[3pt]
-\sin\{2\pi(s-1/2)\}, & 1/2 < s\le 1 .
\end{cases}
\]
Hence, the first half of the row domain is inactive, while the second half contains a smooth signal. This creates a left singular vector that is both smooth and sparse. For the first functional block, the loading is defined on $t\in[0,1]$ by
\[
\bm{v}_{1}(t)
=
\begin{cases}
-\dfrac{1}{2}\cos(4\pi t), & 0\le t < 1/2,\\[3pt]
0, & 1/2\le t\le 1 .
\end{cases}
\]
This loading is smooth on its active region but is zero on part of the functional domain, representing local sparsity.The second loading, $\bm{v}_{2}\in\mathbb{R}^{m_2}$, is generated as a sparse non-functional vector. The entries are first sampled independently from $N(0,1)$, and a subset of them is then set to zero to induce sparsity. The third loading is a smooth dense functional loading,
\[
    \bm{v}_{3}(t)=\cos(\pi t+\pi/2), \qquad 0\le t\le 1 .
\]

The functions $\bm{u}$, $\bm{v}_{1}$, and $\bm{v}_{3}$ are evaluated on regular grids with $n=150$, $m_1=40$, and $m_3=30$ points, respectively, while $\bm{v}_{2}$ has $m_2=20$ entries. The corresponding true blocks are
\[
    \bm{X}_{1}=\bm{u}\bm{v}_{1}^{\top},\qquad
\bm{X}_{2}=\bm{u}\bm{v}_{2}^{\top},\qquad
\bm{X}_{3}=\bm{u}\bm{v}_{3}^{\top}.
\]
This construction introduces sparsity in both singular directions: $\bm{u}$ has an inactive row region, $\bm{v}_{1}$ has an inactive functional subdomain, and $\bm{v}_{2}$ is sparse across non-functional variables. At the same time, the active parts of $\bm{u}$, $\bm{v}_{1}$, and $\bm{v}_{3}$ are smooth. The simulation therefore reflects a setting where smoothness and sparsity are both needed.  Noisy observations are generated by $\bm{Y}_{j}=\bm{X}_{j}+\bm{E}_j$, for $j=1,2,3$, where the entries of $\bm{E}_j$ are independent Gaussian errors. We consider three noise levels, with standard deviations $\sigma=0.12$, $0.40$, and $0.85$, referred to as low, medium, and high noise, respectively. We also consider three sparsity levels, corresponding to $10\%$, $45\%$, and $72\%$ inactive entries in the underlying sparse vectors for $\bm{u}, \bm{v}_1$, and $\bm{v}_2$. Crossing these noise and sparsity levels gives nine simulation settings.

Smoothness penalties are applied to the row direction and to the two functional loading blocks, while the non-functional block is not smoothed. Sparsity is applied to the row direction and to the feature blocks through thresholding. Hence, this construction reflects a setting in which both smoothness and sparsity are needed.

To benchmark the proposed Two-way Smooth+Sparse method (ReHPCA) against existing approaches in the literature, we design the simulation to include six variants and two additional competing methods. Specifically, we compare ReHPCA against the multivariate FPCA of \citet{Happ_2018}, represented by the No-Penalty variant; the regularized multivariate FPCA of \citet{haghbin2023regMFPCA}, represented by the Smooth+Sparse~$\bm{v}$ variant that penalizes only the feature-loading direction; the two-way regularized SVD of \citet{twoway_huang}, represented by the Two-way Smooth variant that imposes smoothness in both singular directions without sparsity; and the sparse PCA formulation of \citet{huang2008sparse}, represented by the Two-way Sparse variant that applies sparsity penalties in both directions. We also include the hybrid functional and vector PCA (HFV-PCA) of \citet{jang2021principal}, which performs dimension reduction using functional principal components followed by a joint PCA, and the penalized matrix decomposition (PMD) of \citet{witten2009penalized}, which uses $\ell_1$ penalties to encourage sparsity in both singular directions. The proposed Two-way Smooth+Sparse method is the only method that combines smoothness and sparsity in both singular directions simultaneously, and it does not reduce to any of the above. This unified simulation design thus provides a direct benchmark of ReHPCA against its closest competitors under identical data-generating conditions. Reconstruction accuracy is measured by the relative Frobenius error $\|\widehat{\bm X}-\bm X\|_F/\|\bm X\|_F$, where $\bm X$ denotes the noise-free signal.

\begin{figure}[!tbh]
    \centering
    \includegraphics[width=0.935\textwidth,keepaspectratio]{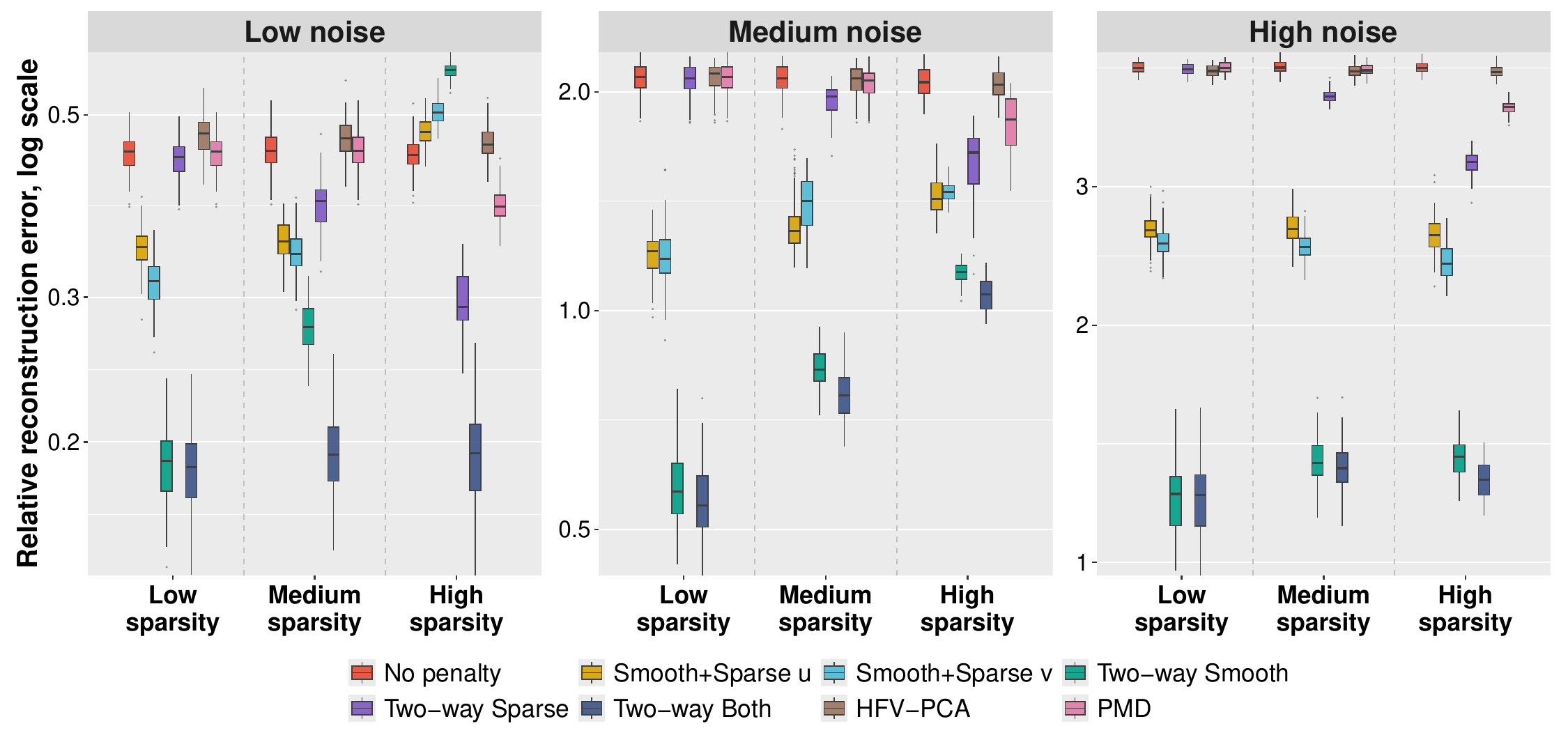}
    \caption{Boxplots of reconstruction error.}
    \label{fig:boxplots1-3}
\end{figure}

\begin{table}[!ht]
\centering
\scriptsize
\caption{Mean relative reconstruction error over simulation runs for the nine noise--sparsity scenarios. Standard deviations are shown in parentheses.}
\label{tab:reconstruction-error-9scenarios}
\resizebox{.8\textwidth}{!}{%
\begin{tabular}{llccc}
\toprule
Noise level & Method & Low sparsity & Medium sparsity & High sparsity \\
\midrule

\multirow{8}{*}{Low noise}
& No penalty
& 0.449 (0.023) & 0.451 (0.026) & 0.449 (0.021) \\
& Smooth+Sparse $\bm{u}$
& 0.344 (0.020) & 0.352 (0.021) & 0.476 (0.017) \\
& Smooth+Sparse $\bm{v}$
& 0.314 (0.021) & 0.340 (0.020) & 0.504 (0.016) \\
& Two-way Smooth
& 0.188 (0.020) & 0.275 (0.018) & 0.566 (0.012) \\
& Two-way Sparse
& 0.442 (0.023) & 0.391 (0.028) & 0.298 (0.025) \\
& Two-way Smooth+Sparse
& \textbf{0.186 (0.020)} & \textbf{0.196 (0.022)} & \textbf{0.195 (0.026)} \\
& HFV-PCA
& 0.472 (0.026) & 0.468 (0.025) & 0.462 (0.021) \\
& PMD
& 0.449 (0.023) & 0.451 (0.025) & 0.388 (0.018) \\
\midrule

\multirow{8}{*}{Medium noise}
& No penalty
& 2.081 (0.106) & 2.079 (0.103) & 2.066 (0.098) \\
& Smooth+Sparse $\bm{u}$
& 1.201 (0.084) & 1.310 (0.114) & 1.439 (0.085) \\
& Smooth+Sparse $\bm{v}$
& 1.194 (0.110) & 1.400 (0.113) & 1.456 (0.043) \\
& Two-way Smooth
& 0.572 (0.068) & 0.831 (0.053) & 1.127 (0.036) \\
& Two-way Sparse
& 2.074 (0.104) & 1.948 (0.093) & 1.606 (0.149) \\
& Two-way Smooth+Sparse
& \textbf{0.553 (0.068)} & \textbf{0.767 (0.061)} & \textbf{1.052 (0.053)} \\
& HFV-PCA
& 2.092 (0.093) & 2.072 (0.099) & 2.051 (0.093) \\
& PMD
& 2.081 (0.106) & 2.061 (0.100) & 1.819 (0.142) \\
\midrule

\multirow{8}{*}{High noise}
& No penalty
& 4.251 (0.070) & 4.259 (0.076) & 4.251 (0.071) \\
& Smooth+Sparse $\bm{u}$
& 2.649 (0.124) & 2.664 (0.133) & 2.605 (0.146) \\
& Smooth+Sparse $\bm{v}$
& 2.551 (0.120) & 2.522 (0.105) & 2.416 (0.122) \\
& Two-way Smooth
& \textbf{1.213 (0.130)} & 1.348 (0.090) & 1.363 (0.079) \\
& Two-way Sparse
& 4.228 (0.070) & 3.913 (0.073) & 3.217 (0.108) \\
& Two-way Smooth+Sparse
& 1.213 (0.132) & \textbf{1.327 (0.093)} & \textbf{1.275 (0.071)} \\
& HFV-PCA
& 4.208 (0.072) & 4.213 (0.077) & 4.205 (0.073) \\
& PMD
& 4.251 (0.070) & 4.225 (0.073) & 3.779 (0.071) \\

\bottomrule
\end{tabular}}
\end{table}

We repeated each of the nine scenarios, corresponding to all combinations of low, medium, and high levels of noise and sparsity, over 100 independent runs. Figure~\ref{fig:boxplots1-3} displays the distribution of relative reconstruction errors across simulation runs, and Table~\ref{tab:reconstruction-error-9scenarios} reports the corresponding means and standard deviations. The results show a consistent advantage for incorporating structure in both singular directions. The unpenalized estimator and HFV-PCA generally have among the largest errors across all noise levels, reflecting their sensitivity to noise. PMD performs similarly to the unpenalized estimator under low sparsity but improves as sparsity increases, although it remains less accurate than ReHPCA. Methods that regularize only one singular direction improve reconstruction accuracy, but their gains are limited because the true signal contains structure in both $\bm{u}$ and $\bm{v}$. Two-way smoothness is especially effective as the noise level increases, while two-way sparsity becomes more useful when the inactive regions are more pronounced. Across the nine scenarios, the combined two-way smoothness and sparsity method gives the best or nearly best performance, with consistently low reconstruction errors across all settings. This agrees with the simulation design, where the underlying signal contains both smooth active regions and sparse inactive regions in the row and feature directions.

\begin{figure}[!bt]
    \centering
    \includegraphics[width=0.79\textwidth]{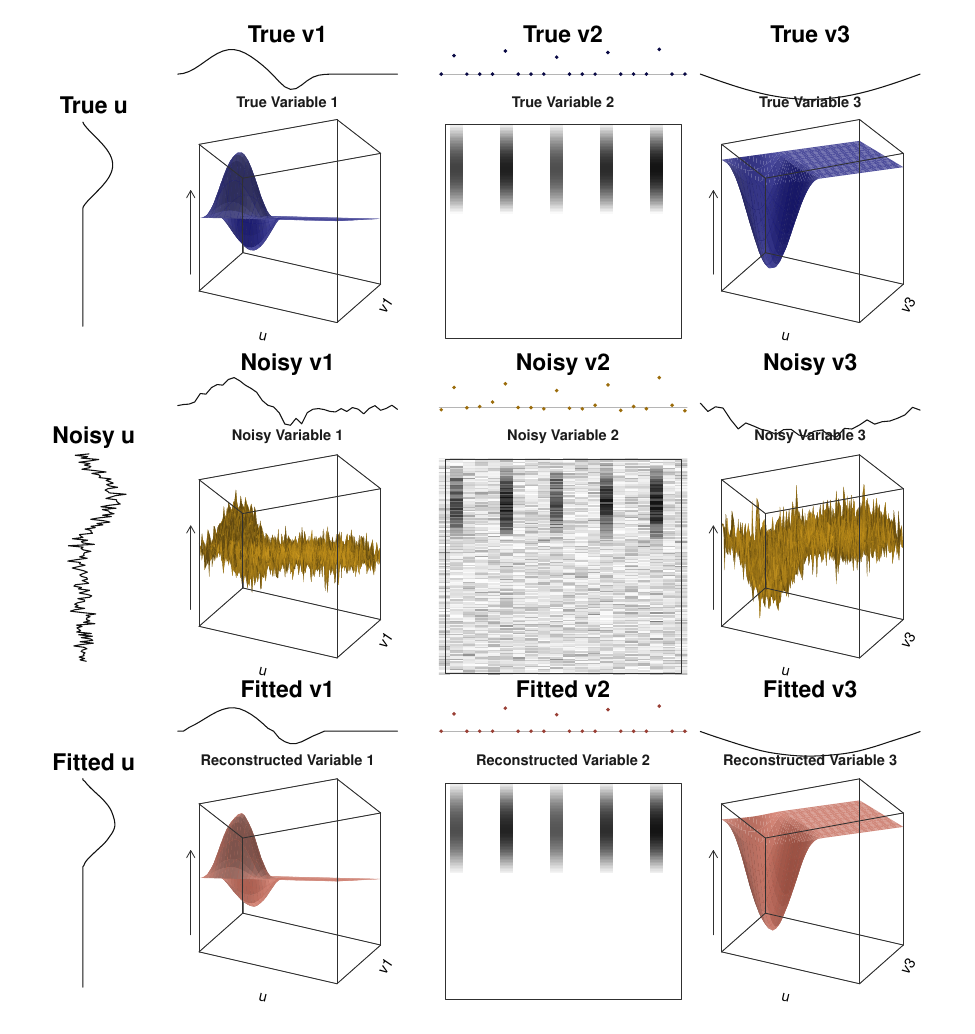}
    \caption{Illustration of the true signal, noisy observation, and rank-one reconstruction using the proposed two-way hybrid regularized PCA method.}
    \label{fig:simulation_results}
\end{figure}

Figure~\ref{fig:simulation_results} illustrates the reconstruction of a three-block hybrid signal, highlighting the effects of smoothness and sparsity regularization. The true signal displays the intended smooth and sparse patterns in both directions. After adding noise, these patterns become substantially less clear, especially in the functional surfaces and in the sparse vector block. The fitted component, obtained using the proposed two-way hybrid approach, recovers the main structure of the row score and the three loading blocks while removing much of the high-frequency noise. In particular, the fitted result preserves the zero region in the row direction, the local inactive region in the first functional loading, and the sparse pattern in the non-functional block.

\section{Real Application}
\label{sec:Application}
We apply the proposed method to the UCI Bike Sharing data \citep{fanaee2013bike}. The data contain hourly bike-rental counts together with weather and calendar information. This example is well suited for the proposed framework because the observations have a natural two-way hybrid structure. The row direction is calendar time, indexed by ordered days, while the feature direction contains both functional and non-functional variables. For each day, the hourly bike-rental count, temperature, humidity, and wind speed are treated as functional curves observed over the 24 hours of the day. Daily calendar and weather indicators are treated as non-functional covariates.

The hourly variables were arranged into daily curves, so that each row of the data matrix corresponds to one calendar day and each functional block contains 24 hourly measurements. The categorical daily variables were represented by dummy variables, and the resulting non-functional covariates were concatenated with the functional blocks. The functional blocks were centered and scaled, and the non-functional covariates were standardized columnwise before model fitting.

Table~\ref{tab:bike_variables_simple} summarizes the variables used in the analysis. The hourly bike-rental count is the main functional block, while the hourly weather curves and daily covariates provide additional information about the structure of bike demand.

\begin{table}[!t]
\centering
\caption{Variables in the bike-sharing data under the current hybrid representation.}
\label{tab:bike_variables_simple}
\resizebox{.8\textwidth}{!}{\begin{tabular}{llcc}
\toprule
Variable & Meaning & Type & Component \\
\midrule
Calendar day 
& One row of the data matrix 
& Row direction 
& $\bm{u}$ \\
\midrule
Bike count 
& Hourly number of bike rentals 
& \multirow{4}{*}{Functional} 
& $\bm{v}_1$ \\
Temperature 
& Hourly temperature 
&  
& $\bm{v}_2$ \\
Humidity 
& Hourly humidity 
&  
& $\bm{v}_3$ \\
Wind speed 
& Hourly wind speed 
&  
& $\bm{v}_4$ \\
\midrule
Daily temperature 
& Daily average temperature 
& \multirow{6}{*}{Non-functional} 
& \multirow{6}{*}{$\bm{v}_N$} \\
Daily apparent temperature 
& Daily average apparent temperature 
&  
&  \\
Daily humidity 
& Daily average humidity 
&  
&  \\
Daily wind speed 
& Daily average wind speed 
&  
&  \\
Season 
& Season indicators 
&  
&  \\
Day type 
& Weekday and weekend indicators 
&  
&  \\
\bottomrule
\end{tabular}}
\end{table}

We compare two approaches. The first is the unregularized hybrid PCA baseline, denoted by HPCA. This baseline corresponds to the hybrid PCA framework of \citet{jang2021principal} applied to the two-way hybrid structure of the bike-sharing data. The second is the proposed regularized hybrid PCA method, denoted by ReHPCA. In ReHPCA, smoothness and sparsity penalties are applied in both the row direction and the functional loading direction. The row-direction penalty reflects the ordering of the observations by calendar day, while the functional loading penalties reflect the hourly structure of the curves over the time-of-day domain. Non-functional covariates are not smoothed, but they are allowed to enter the sparsity regularization.

\begin{figure}[!tb]
    \centering
    \includegraphics[width=\textwidth,keepaspectratio]{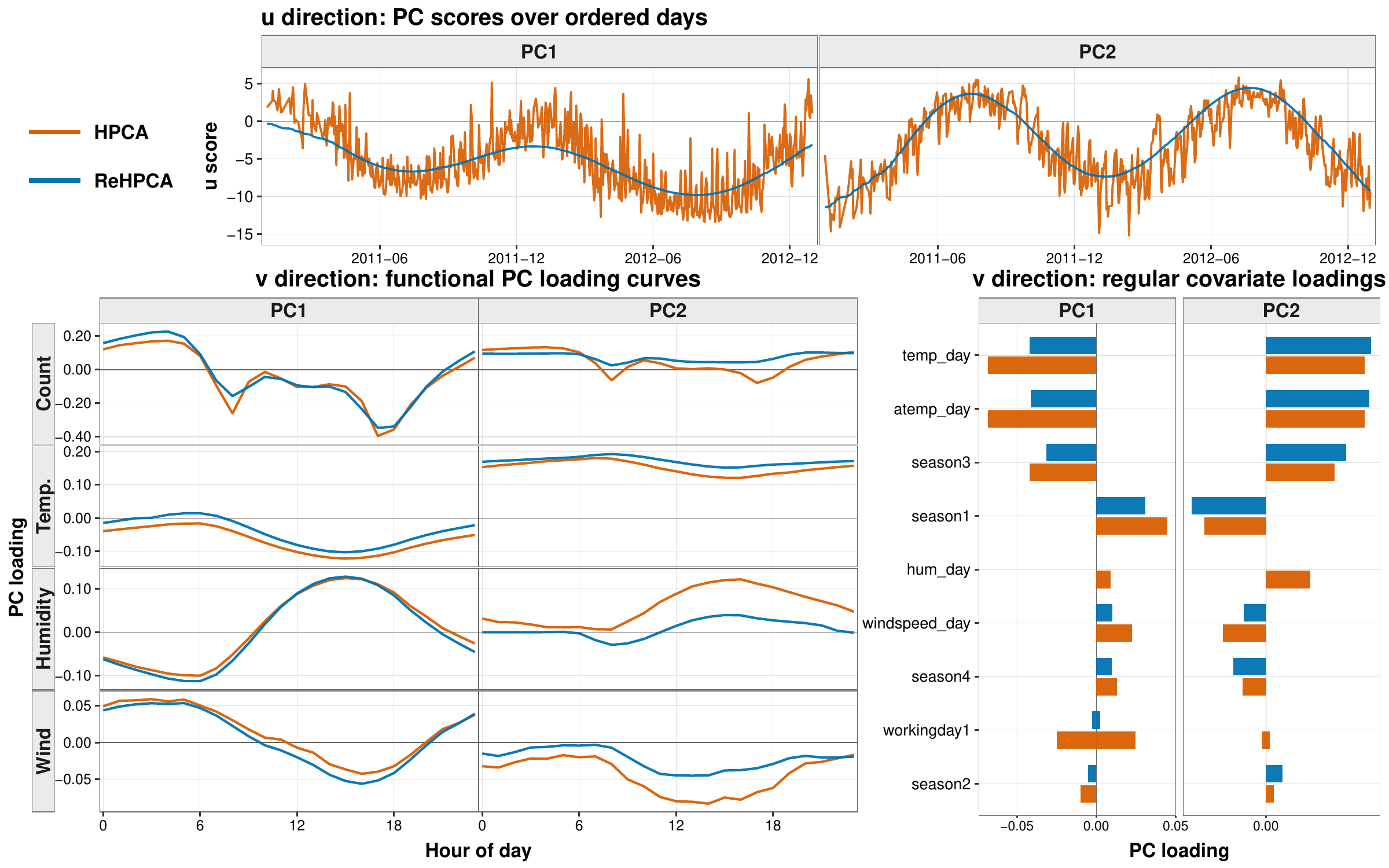}
    \caption{Comparison of HPCA and ReHPCA components for the bike-sharing data.}
    \label{fig:bike_compare_u_and_v_HPCA_ReHPCA}
\end{figure}

Figure~\ref{fig:bike_compare_u_and_v_HPCA_ReHPCA} compares the first two components estimated by HPCA and ReHPCA. The top panel shows the row scores over ordered calendar days. Compared with HPCA, ReHPCA produces smoother score trajectories, reducing short-term day-to-day fluctuations while preserving the main seasonal patterns. The lower-left panel shows the functional loading curves for count, temperature, humidity, and wind speed over the hour of day. The estimated curves suggest that the amount of smoothing differs across functional blocks, with more irregular hourly loading patterns receiving stronger regularization than smoother loading patterns. This reflects the use of block-specific smoothing parameters, allowing each functional variable to be regularized according to its own noise level and temporal structure. The right panel shows the loadings for the non-functional covariates. ReHPCA yields a more selective representation by shrinking several small effects to zero or nearly zero. For example, the weekday and weekend indicators are removed from the first component, while the second component retains the dominant effects of daily temperature, apparent temperature, and seasonal indicators but eliminates weaker contributions such as daily humidity and the day-type indicators. Overall, ReHPCA preserves the main calendar and weather-related structure while producing smoother functional loadings and sparser, more interpretable non-functional loadings.

\begin{figure}[!bt]
    \centering
    \includegraphics[width=1\textwidth]{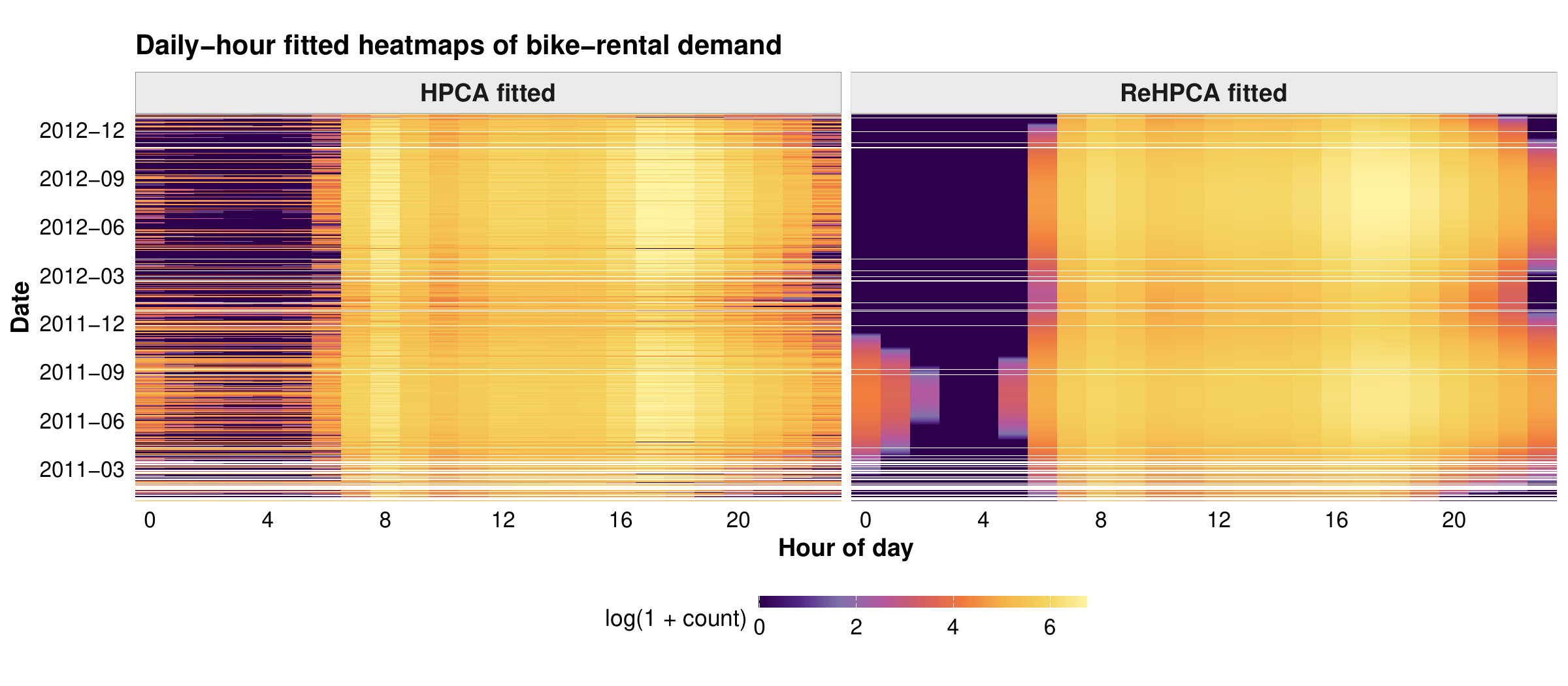}
    \caption{Daily-hour reconstructed heatmaps of bike-rental demand for HPCA and ReHPCA.}
    \label{fig:bike_heatmap}
\end{figure}

Figure~\ref{fig:bike_heatmap} compares the reconstructed daily-hour bike-rental surfaces from HPCA and ReHPCA. Both methods recover the dominant daily pattern: low demand during early morning hours and higher demand during daytime and evening hours. However, the HPCA reconstructed surface contains more abrupt horizontal striping across days and sharper block-like transitions across hours. The ReHPCA reconstructed surface is smoother in both directions. This is consistent with the goal of the proposed method: the reconstructed structure should capture the main daily-hour rental pattern without retaining unnecessary local roughness.

\begin{figure}[!t]
\centering
\includegraphics[width=0.95\textwidth]{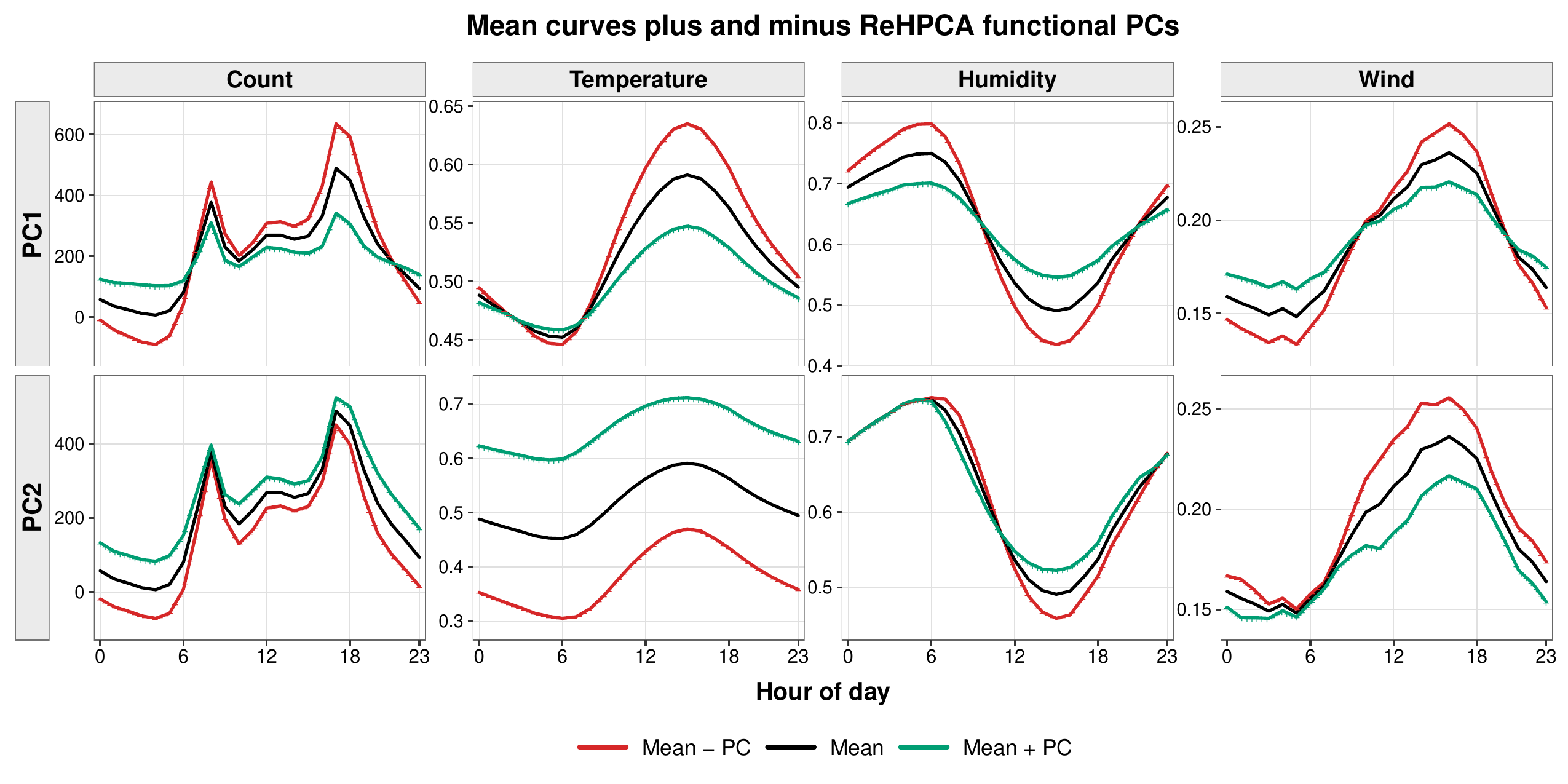}
\caption{Mean curves plus and minus the first two ReHPCA functional PCs for the bike-sharing data.}
\label{fig:bike_mean_pm_rehpca}
\end{figure}

Figure~\ref{fig:bike_mean_pm_rehpca} illustrates the effect of the first two ReHPCA components on the functional variables by perturbing the mean curve in the positive and negative component directions. The first component mainly modifies the overall daily rental profile. In the rental-count curve, the largest changes occur around the morning and evening commuting peaks, especially near the evening peak around 17:00--18:00. This component is also associated with systematic changes in the weather curves: one direction corresponds to higher afternoon temperature, lower afternoon humidity, and stronger afternoon wind, while the opposite direction gives cooler and more humid profiles. The second component captures a different mode of daily variation. For bike count, it changes the relative strength of the evening peak and the late-night/early-morning levels, producing a sharper evening peak in one direction and a flatter daily profile in the other. The associated weather changes are more moderate than those in the first component, but they still show coordinated differences in afternoon temperature, humidity, and wind speed. Overall, the figure shows that ReHPCA components are interpretable on the original hourly scale and describe joint variation between rental demand and daily weather patterns.

This application demonstrates how the proposed framework can be used to analyze data with both two-way structure and mixed feature types. By regularizing the row scores, functional loadings, and non-functional features effects within a single model, ReHPCA produces components that are smoother, more selective, and easier to interpret than the unregularized HPCA baseline. The results show that the method can recover meaningful temporal patterns in bike demand while jointly describing their association with hourly weather curves and daily calendar variables.

\section{Discussion}
\label{sec:discussion}

This paper proposed a regularized PCA framework for two-way hybrid data. The method is designed for settings in which several types of measurements are observed on the same units, including functional variables, non-functional features, images, surfaces, or other gridded objects. By formulating the problem as a regularized rank-one approximation, the approach provides a direct extension of PCA and SVD while allowing the regularization to reflect the structure of each data block.

A central feature of the proposed framework is that different penalties can be combined and applied to the principal component loadings, the principal component scores, or both. This allows the method to adapt the form of regularization to the structure of each direction of the data matrix. For example, functional blocks can be smoothed to reduce noise and improve interpretability, while non-functional blocks can be left unsmoothed because they do not have an intrinsic functional ordering. Sparsity penalties can be used to select relevant variables or active regions, and when the row direction is ordered, regularization can also be imposed on the left singular vector. As a result, the framework provides a flexible two-way formulation that includes several existing PCA variants as special cases.

The simulation study shows that using structure in both singular directions can improve reconstruction accuracy. In particular, when the true signal contains both smooth and sparse features, the combined two-way smoothness and sparsity penalty performs better than unregularized PCA and methods that regularize only one direction. The bike-sharing application further illustrates the practical value of the method. ReHPCA produces smoother score trajectories, more stable functional loadings, and more selective non-functional covariate effects, while preserving interpretable daily and hourly patterns in bike demand.

The proposed methodology is implemented in the \texttt{ReMPCA} package in \texttt{R}, which provides a unified implementation for structured and hybrid PCA models. The package allows users to specify block-specific penalties, tune regularization parameters, and visualize the fitted scores, loadings, and reconstructions. This makes the method applicable beyond the examples considered in this paper.

Several extensions remain for future work. The present framework is based on a linear low-rank representation, which is attractive for interpretation but may be limited when the dominant structure is nonlinear. One direction for future work is to develop nonlinear extensions of the proposed framework, such as functional autoencoder models for hybrid data \citep{2024cao,FAE2021}. Another important extension is to accommodate irregularly observed or partially missing functional data. Overall, the proposed framework provides a practical and interpretable approach for dimension reduction in modern datasets with multiple data types and structure in both matrix directions.


\section*{AI Use Disclosure}
The authors used OpenAI's ChatGPT for assistance with manuscript formatting, grammar correction, and language polishing. All AI-assisted content was carefully reviewed and validated by the authors, who take full responsibility for the manuscript's content, accuracy, originality, and integrity.


\section*{Supplementary Material}
An additional real-data application using the UCI Appliances Energy Prediction data is provided in the Supplementary Material. This application illustrates the proposed ReHPCA framework in the building-energy and environmental monitoring domain and includes comparisons with HPCA.


\begin{acknowledgement}
The authors sincerely thank the Editor and the anonymous reviewers for their careful reading of the manuscript and for their constructive comments and suggestions. Their feedback helped improve the clarity, presentation, accessibility, and practical relevance of the paper.
\end{acknowledgement}

\bibliographystyle{jds2}
\bibliography{JDSbib}

\end{document}